\documentclass[aps,prd,preprintnumbers,superscriptaddress,nofootinbib,notitlepage,floatfix,preprint]{revtex4-2}
\usepackage[pdftex]{graphicx}
\usepackage{bm,latexsym,amsmath,amssymb,amsfonts,mathrsfs}
\usepackage{float}
\usepackage{physics}
\usepackage{color}
\usepackage{comment}
\usepackage{here}
\usepackage{cancel}
\usepackage{empheq}
\usepackage{stmaryrd}

\allowdisplaybreaks[1]
\usepackage[pdftex,colorlinks=true,linkcolor=blue,citecolor=cyan,backref=page]{hyperref}
\makeatletter
\let\MYcaption\@makecaption
\makeatother

\usepackage{subcaption}
\makeatletter
\let\@makecaption\MYcaption
\makeatother

\renewcommand{\theequation}{\arabic{section}.\arabic{equation}}
\makeatletter
\@addtoreset{equation}{section}

\makeatother
\begin{document}
\title{A new rotating Chazy--Curzon spacetime: an exact, asymptotically flat, stationary, and axisymmetric vacuum solution}
%
\author{Akihito~Katsumata\footnote{Author to whom any correspondence should be addressed.}}
\email[Email: ]{a.katsumata@rikkyo.ac.jp}
\affiliation{National Institute of Technology, Oyama College, Oyama, Tochigi 323-0806, Japan}
\affiliation{Department of Physics, Rikkyo University, Toshima, Tokyo 171-8501, Japan}
\author{Tomohiro~Harada}
\email[Email: ]{harada@rikkyo.ac.jp}
\affiliation{Department of Physics, Rikkyo University, Toshima, Tokyo 171-8501, Japan}
\date{\today}
%
\begin{abstract}
We present a new exact solution of the four-dimensional vacuum Einstein's equation, which describes a stationary, axisymmetric, and asymptotically flat spacetime. It is obtained by taking a non-trivial large-deformation limit of the $\delta$-Kerr solution, and is uniquely characterized by the ADM mass and angular momentum. In the no-rotation limit, the new solution reduces to the Chazy--Curzon solution or the ``Weyl monopole'', implying that it can be regarded as a rotating generalization of the Chazy--Curzon solution. There exists an upper limit of the angular momentum, at which it coincides with the extremal Kerr solution. We show that the spacetime has central and ring singularities on the equatorial plane. It has no event horizon but an ergoregion surrounded by outer and inner ergosurfaces. The Kretschmann invariant near the central singularity diverges in a way depending on the direction of approach except along the axis, where it remains finite. Furthermore, we calculate its relativistic multipole moments. The new solution will provide a useful alternative to the Kerr solution for modeling the exterior metric of rotating compact objects.
\end{abstract}
\preprint{RUP-26-40}
\maketitle
\newpage
\tableofcontents

\section{Introduction}\label{sec:intro}
Recent advances in observational techniques enable us to probe the strong-field regime around supermassive compact objects. For example, the Event Horizon Telescope Collaboration has captured images of the supermassive compact object at the center of our galaxy, Sagittarius~A* (Sgr~A*)~\cite{EventHorizonTelescope:2022wkp,EventHorizonTelescope:2022apq,EventHorizonTelescope:2022wok,EventHorizonTelescope:2022exc,EventHorizonTelescope:2022urf,EventHorizonTelescope:2022xqj,EventHorizonTelescope:2024hpu,EventHorizonTelescope:2024rju,Vagnozzi:2022moj}. In addition, the orbital motions of S-stars around Sgr~A* have been investigated~\cite{Ghez:2000ay,Schodel:2002py,Ghez:2003rt,Gillessen:2008qv,Ghez:2008ms,Saida:2024cjc,Dayem:2026ktt}. These observations provide us with important insights into the nature of the spacetime geometry around such objects. Therefore, a theoretical understanding of possible spacetime geometries around compact objects is essential for interpreting and discussing the results of the observations.

Although these supermassive compact objects are usually considered to be Kerr black holes (BHs)~\cite{Kerr:1963ud}, their true identity remains unclear. According to the uniqueness theorems~\cite{Israel1967,Israel:1967za,Carter:1971zc,Hawking:1971vc,Robinson:1975bv}, an asymptotically flat, stationary vacuum BH that is regular on and outside the event horizon must be a Kerr BH, and in the static case a Schwarzschild BH~\cite{Sch1916}. However, the current observations cannot completely exclude other possibilities, since the observable quantities are subject to observational uncertainties and can be degenerate among different spacetimes. Motivated by this, various alternative spacetimes to the Kerr BH, such as naked singularity spacetimes~\cite{Abdikamalov:2019ztb,Lora-Clavijo:2023ukh,Katsumata:2025jrf}, have been investigated.

One of the alternative spacetimes that have attracted the attention of many researchers is the $\delta$-Kerr spacetime~\cite{Toktarbay:2014yru,Allahyari:2019umx,Frutos-Alfaro:2016arb}, which is an exact, stationary, axisymmetric, asymptotically flat, and vacuum solution of Einstein's equation. The spacetime is known as a rotating generalization of the Zipoy--Voorhees (ZV) spacetime~\cite{Zipoy:1966btu,Voorhees:1970ywo}. The $\delta$-Kerr spacetime is characterized by three parameters, i.e., the mass, rotation, and deformation, and it includes the Kerr and ZV spacetimes as special cases. Although the $\delta$-Kerr spacetime generically possesses naked singularities, it has been studied as a model of the external solution of a rotating and deformed compact object alternative to the Kerr BH. For example, its relativistic multipole moments~\cite{Toktarbay:2014yru,Frutos-Alfaro:2016arb}, quasinormal modes~\cite{Allahyari:2019umx}, shadow~\cite{Li:2022eue}, and thick accretion disks~\cite{Faraji:2022tjq} have been investigated. Furthermore, the $\delta$-Kerr solution has been tested with the X-ray data of BH candidates~\cite{Tao:2023hou}.

The ZV spacetime reduces to the Chazy--Curzon (CC) spacetime~\cite{Chazy:1924,Curzon:1925}, which is a static and axisymmetric vacuum solution, in the limit $\delta \to \infty$ with its ADM mass~\cite{Arnowitt:1960es} held fixed (see e.g.,~\cite{Katsumata:2025jrf}). By analogy, one expects that a rotating CC spacetime can be obtained by taking such a deformation limit of the $\delta$-Kerr spacetime, a rotating generalization of the ZV spacetime. Based on this idea, a rotating CC spacetime has been derived in Ref.~\cite{Turimov:2025txp}. However, although the metric obtained there has a $g_{t\phi}$ component and appears to be rotating, it can be transformed into the static CC solution by a coordinate transformation (see Appendix~\ref{subsec:ap_obtain_NRCC}). Thus, it does not describe a genuinely rotating spacetime. Therefore, in this paper, we revisit the deformation limit of the $\delta$-Kerr spacetime and derive a previously unknown, genuinely rotating CC solution by taking the limit appropriately. The resulting solution is characterized by two parameters, the mass and the rotation. It reduces to the static CC spacetime in the no-rotation limit and to the extremal Kerr spacetime in the extremal-rotation limit. Note that although rotating generalizations of the CC spacetime have been presented by Cosgrove~\cite{Cosgrove:1977b} and Hern\'{a}ndez-Pastora~et~al.~\cite{Hernandez1993} (the former has been obtained as a limit of the generalized Tomimatsu--Sato solutions~\cite{Cosgrove:1977a}), and a slowly rotating CC solution has been obtained in Ref.~\cite{Montero-Camacho:2014bza}, our new exact solution is different from these previous solutions (see Sec.~\ref{subsec:slow_rot} and Appendix~\ref{ap:R_M_M}). The new solution may be useful as an alternative to the Kerr solution for modeling the exterior spacetime of rotating compact objects.

This paper is organized as follows. In Sec.~\ref{sec:NRCCS}, we present the explicit metric of the new rotating CC spacetime in the spherical and Weyl canonical coordinates. In Sec.~\ref{sec:cases}, we consider several important limits of the new solution, i.e., the no-rotation, extremal-rotation, and slow-rotation limits. In Sec.~\ref{sec:BP}, we investigate the basic properties of the new spacetime, such as the asymptotic behavior, the Kretschmann invariant and singularities, ergosurfaces and the ergoregion, the absence of a Killing horizon, and the relativistic multipole moments. Finally, in Sec.~\ref{sec:sum_con}, we summarize our results and present the conclusions. In Appendix~\ref{app:KI}, we present the detailed calculation of the Kretschmann invariant using the Newman--Penrose formalism~\cite{Newman:1961qr} and the Ernst potential~\cite{Ernst:1967by,Ernst:1968}. In Appendix~\ref{ap:R_M_M}, we show the detailed calculation of the relativistic multipole moments. The multipole moments of the new solution are compared with those of the previous rotating CC solutions obtained by Cosgrove~\cite{Cosgrove:1977b} and Hern\'{a}ndez-Pastora~et~al.~\cite{Hernandez1993}. In Appendix~\ref{app:dev}, we show the detailed derivation of the new solution as a limit of the $\delta$-Kerr spacetime and verify that it indeed satisfies the vacuum Einstein's equation. Throughout this paper, the geometrical units with $G=c=1$ and the sign convention for the metric $(-,+,+,+)$ are used unless otherwise stated. 

\section{A new rotating Chazy--Curzon spacetime} \label{sec:NRCCS}
In this section, we present a new rotating generalization of the CC spacetime. The spacetime is an asymptotically flat, stationary, axisymmetric, and vacuum solution of Einstein's equation. We give the metrics in spherical coordinates and Weyl canonical coordinates.

\subsection{Metric in spherical coordinates}
Using the spherical coordinates $(t,R,\theta,\phi)$, where $-\infty < t < \infty$, $R>0$, $0 \leq \theta \leq \pi$, and $0 \leq \phi < 2\pi$, the line element in stationary, axisymmetric vacuum spacetimes can be written as
\begin{align}
   \dd{s}^2 &= - f \left( \dd{t} + A \dd{\phi} \right)^2 + \frac{1}{f} \left[ \mathrm{e}^{2\gamma} \left( \dd{R}^{2} + R^2 \dd{\theta}^2 \right) + R^2 \sin^2 \theta \dd{\phi}^2 \right] \label{eq:newmet_sc} \\[8pt]
   &= -f \dd{t}^2 -2fA \dd{t} \dd{\phi} + \frac{\mathrm{e}^{2\gamma}}{f} \dd{R}^2 + \frac{\mathrm{e}^{2\gamma}}{f} R^2 \dd{\theta}^2 + \left( \frac{1}{f} R^2 \sin^2 \theta -f A^2 \right) \dd{\phi}^2, \label{eq:newmet_rc}
\end{align}
where $f$, $A$, and $\gamma$ are metric functions that depend only on $R$ and $\theta$.

A previously unknown exact solution of the four-dimensional vacuum Einstein's equation is obtained from the $\delta$-Kerr spacetime~\cite{Toktarbay:2014yru,Allahyari:2019umx,Frutos-Alfaro:2016arb}, which is characterized by the mass parameter $m$, the rotation parameter $\bar{a}$, and the deformation parameter $\delta$. We take a large-deformation limit $\delta \to \infty$ with $m$ and $k := q \sigma$ held fixed, where $q = \delta - 1$ and $\sigma = \sqrt{m^2 - \bar{a}^2}$, so that the ADM mass $M = m + k$ and angular momentum $J = \bar{a}(m + 2k)$ of the $\delta$-Kerr spacetime~\cite{Toktarbay:2014yru} remain finite and non-zero. A detailed derivation of the new solution, along with verification that it is indeed an exact vacuum solution, is provided in Appendix~\ref{app:dev}. The new exact spacetime depends on two parameters, the mass and the rotation. As we will see in Sec.~\ref{subsec:SCC}, when the rotation parameter vanishes, the solution reduces to the static CC spacetime. In this sense, it represents a new rotating generalization of the CC spacetime.

The metric functions of the new rotating CC solution are given by
\begin{align}
   f &= \frac{N \mathrm{e}^{-2k/R}}{  (P + m/R)^{2} + H^2 (m/R)^2}, \label{eq:f} \\[4pt]
   A &= 2 m \left\{ -1 + \frac{ \mathrm{e}^{2k/R}}{N} \left[ \left(P + \frac{m}{R} \right) \sin^{2} \theta \cosh S + P H \cos \theta \right] \right\}, \label{eq:omega}\\[4pt]
   \mathrm{e}^{2\gamma} &= N \mathrm{e}^{-k^{2} \sin^2 \theta/R^2 },
\label{eq:gamma}
\end{align}
where $N$, $P$, $H$, and $S$ are functions of $R$ and $\theta$ defined by
\begin{align}
    N &= P^2 - \frac{m^2}{R^2} \sin^2 \theta \cosh^{2} S, \quad
    P = 1 - \frac{m k}{R^2} \sin^2 \theta, \label{eq:NRCC_N_P_H} \\[8pt]
    H &= \cos \theta \cosh S - \sinh S, \quad S = \frac{2k\cos\theta}{R}, \label{eq:NRCC_N_P_H_2}
\end{align}
and $m$ and $k$ are constants given by
\begin{align}
  m = M-k, \quad k = \sqrt{M(M-a)}. \label{eq:new_rot_CC_met_paras}
\end{align}
The spacetime is characterized by two parameters, $M$ ($M > 0$) and $a$ ($0 \leq a \leq M$). The asymptotic expansion identifies $M$ as the ADM mass and $J=aM$ as the ADM angular momentum~\cite{Arnowitt:1960es}. Thus, $a=J/M$ is the ADM angular momentum per unit mass. As shown in Secs.~\ref{subsec:SCC} and~\ref{subsec:Ex_Kerr}, $a=0$ and $a=M$ reduce to the static CC and extremal Kerr spacetimes, respectively.

\subsection{Metric in Weyl--Lewis--Papapetrou form}
Introducing the Weyl canonical coordinates $(\rho,z)$, where $0 \leq \rho < \infty$ and $-\infty < z < \infty$, as
\begin{align}
    \rho = R \sin \theta, \quad z = R \cos \theta, \label{eq:WLP_ct}
\end{align}
the solution~\eqref{eq:newmet_sc} can be rewritten in Weyl--Lewis--Papapetrou (WLP) form~\cite{Griffiths:2009dfa} as
\begin{align}
  \dd s^{2} &= -f \, \left( \dd{t} + A \dd{\phi} \right)^2
  + f^{-1} \left[ \mathrm{e}^{2\gamma} \left( \dd{\rho}^2 + \dd{z}^2 \right)
  + \rho^2 \dd{\phi}^2 \right] \label{eq:met_WLP_form} \\[8pt]
  &= - f \dd{t}^2 - 2 f A \dd{t} \dd{\phi} + \frac{ \mathrm{e}^{2\gamma} }{f} \dd{\rho}^2  + \frac{ \mathrm{e}^{2\gamma}}{f} \dd{z}^2 + \left( \frac{\rho^2}{f} -  f A^2 \right) \dd{\phi}^2.
\end{align}
The metric functions of the new rotating CC spacetime, given by Eqs.~\eqref{eq:f}--\eqref{eq:gamma}, are rewritten as
\begin{align}
   f &= \frac{N \mathrm{e}^{-2k/R}}{  (P + m/R)^{2} + H^2 (m/R)^2}, \label{eq:S_f_WLP} \\[8pt]
   A &= 2 m \left\{ -1 + \frac{ \mathrm{e}^{2k/R}}{N} \left[ \left(P + \frac{m}{R} \right) \frac{\rho^2 \cosh S}{R^2}  + \frac{P H z}{R} \right] \right\}, \\[8pt]
   \mathrm{e}^{2\gamma} &= N \mathrm{e}^{-k^{2} \rho^2/R^4 }, \label{eq:S_gamma_WLP}
\end{align}
where $N$, $P$, $H$, $S$, and $R$ are now regarded as functions of $\rho$ and $z$:
\begin{align}
    N &= P^2 - \frac{m^2 \rho^2}{R^4} \cosh^{2} S, \quad
    P = 1 - \frac{m k \rho^2}{R^4}, \quad
    H = \frac{z \cosh S}{R}  - \sinh S, \\[8pt]
    S &= \frac{2 k z}{R^2}, \quad R = \sqrt{\rho^2 + z^2}, \label{eq:NRCC_met_func_s_R}
\end{align}
and the constants $m$ and $k$ are given by Eq.~\eqref{eq:new_rot_CC_met_paras}.

We should note that since the new solution is invariant under $z \to -z$ (i.e., $\theta \to \pi - \theta$), it possesses reflection symmetry with respect to the equatorial plane, i.e., $\mathbb{Z}_2$ symmetry.

\section{Several important limits} \label{sec:cases}
In this section, we consider several important limits of the new rotating CC spacetime. We first show that the new solution reduces to the static CC spacetime and the extremal Kerr spacetime in the no-rotation limit ($a=0$) and the extremal-rotation limit ($a=M$), respectively. We then consider the slow-rotation limit ($a/M \ll 1$).

\subsection{No-rotation limit: Chazy--Curzon spacetime} \label{subsec:SCC}
First, let us consider the no-rotation limit, $a=0$. In this limit, the constants in Eq.~\eqref{eq:new_rot_CC_met_paras} become
\begin{align}
    m=0, \quad k=M,
\end{align}
and hence the functions in Eqs.~\eqref{eq:NRCC_N_P_H} and~\eqref{eq:NRCC_N_P_H_2} become
\begin{align}
    N = 1, \quad P = 1, \quad H = \cos \theta \cosh S - \sinh S, \quad S = \frac{2M \cos \theta}{R}.
\end{align}
Then, the metric functions~\eqref{eq:f}--\eqref{eq:gamma} reduce to
\begin{align}
    f = \mathrm{e}^{-2M/R}, \quad A = 0, \quad \mathrm{e}^{2\gamma} = \mathrm{e}^{-M^2 \sin^2 \theta / R^2}.
\end{align}
Substituting these into Eq.~\eqref{eq:newmet_sc}, we obtain
\begin{align}
    \dd{s}^2 = -\mathrm{e}^{-2M/R} \dd{t}^2 + \mathrm{e}^{ \left( 2M/R \right) - \left( M^2 \sin^2 \theta / R^2 \right) } \left( \dd{R}^2 + R^2 \dd{\theta}^2 \right) + \mathrm{e}^{2M/R} R^2 \sin^2 \theta \dd{\phi}^2.
\end{align}
This is the static CC spacetime in spherical coordinates (see e.g.,~\cite{Griffiths:2009dfa,Katsumata:2025jrf}). Thus, the new solution reduces to the static CC solution when the rotation parameter vanishes. Furthermore, taking $M=0$, we obtain the Minkowski spacetime:
\begin{align}
    \dd{s}^2 = -\dd{t}^2 + \dd{R}^2 + R^2 \left( \dd{\theta}^2 + \sin^2 \theta \dd{\phi}^2 \right).
\end{align}

\subsection{Extremal-rotation limit: Extremal Kerr spacetime} \label{subsec:Ex_Kerr}
Next, let us consider the extremal-rotation limit, $a=M$. To see the relation to the Kerr spacetime, it is convenient to introduce the radial coordinate $r := R + m$, which corresponds to the Boyer--Lindquist-like radial coordinate of the $\delta$-Kerr solution (see Appendix~\ref{app:dev}). Since $\dd{r} = \dd{R}$, this transformation merely shifts the origin of the radial coordinate. For $a = M$, we have
\begin{align}
    m = M, \quad k = 0,
\end{align}
so that $S = 0$ and $R = r-M$. Then, the functions $N$, $P$, and $H$ become
\begin{align}
    N = 1 - \frac{M^2 \sin^2 \theta}{(r-M)^2} , \quad P = 1, \quad H = \cos \theta,
\end{align}
and substituting them into Eqs.~\eqref{eq:newmet_rc}--\eqref{eq:gamma}, we obtain after some simplification
\begin{align}
    \dd{s}^2 &= - \left( 1 - \frac{2 M r }{ \Sigma } \right) \dd{t}^2 -\frac{4 M^2 r \sin^2 \theta }{\Sigma} \dd{t} \dd{\phi} + \frac{\Sigma}{(r - M)^2} \dd{r}^2 \notag \\[4pt]
    &\quad \quad  + \Sigma \dd{\theta}^2 + \left( r^2 + M^2 + \frac{2 M^3 r \sin^2 \theta }{\Sigma} \right) \sin^2 \theta \dd{\phi}^2,
\end{align}
where $\Sigma = r^2 + M^2 \cos^2 \theta$. This is the extremal Kerr spacetime in the Boyer--Lindquist coordinates (see e.g.,~\cite{Poisson:2009pwt}). Thus, the new solution reduces to the extremal Kerr spacetime for $a = M$. Together with the result in Sec.~\ref{subsec:SCC}, we can see that the new rotating CC spacetime interpolates between the static CC spacetime ($a = 0$) and the extremal Kerr spacetime ($a = M$).

\begin{figure}[hbtp]
  \centering
  \includegraphics[scale=0.5]{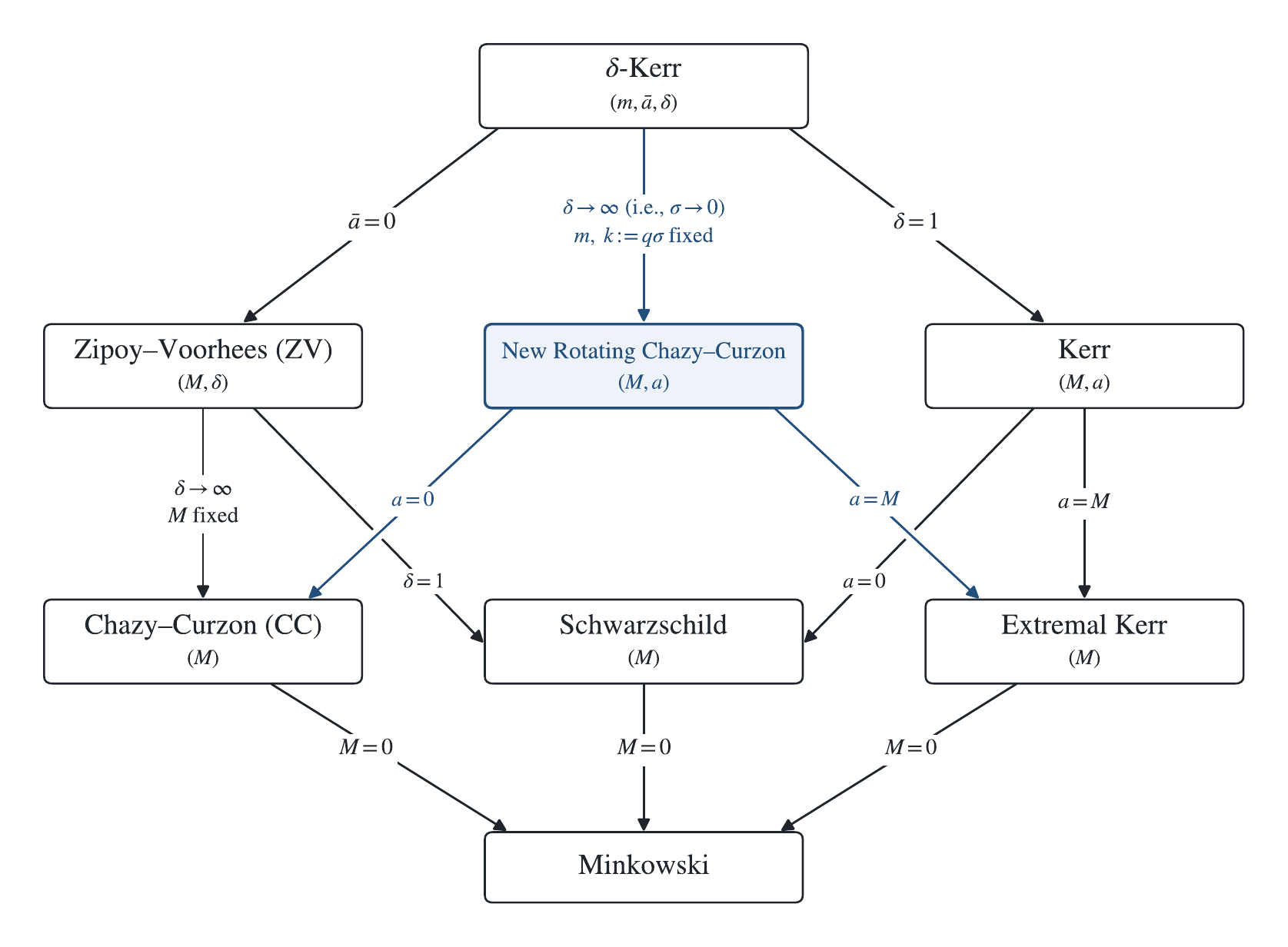}
  \caption{Relations between the new rotating CC spacetime and other known spacetimes. The parameters characterizing each spacetime are shown in parentheses, and each arrow indicates the limit or the parameter choice labeled beside it. The new rotating CC spacetime (highlighted in blue) is obtained from the $\delta$-Kerr spacetime by taking the limit $\delta \to \infty$ (i.e., $\sigma \to 0$) with $m$ and $k := q\sigma$ held fixed, and it reduces to the static CC spacetime for $a = 0$ and to the extremal Kerr spacetime for $a = M$.}
  \label{fig:spacetime_diagram}
\end{figure}

Figure~\ref{fig:spacetime_diagram} summarizes the relations between the new rotating CC spacetime and other known spacetimes. Note that the static CC and extremal Kerr spacetimes, which are connected by the new solution, can also be obtained from the $\delta$-Kerr spacetime via the ZV and Kerr spacetimes, respectively. Furthermore, the ZV and Kerr spacetimes reduce to the Schwarzschild spacetime for $\delta = 1$ and $a = 0$, respectively, and all of the static CC, Schwarzschild, and extremal Kerr spacetimes reduce to the Minkowski spacetime for $M = 0$.

\subsection{Slow-rotation limit} \label{subsec:slow_rot}
Now, let us consider the slow-rotation limit, $a/M \ll 1$. Expanding the line element~\eqref{eq:newmet_rc} up to the first order in $a/M$, we obtain
\begin{align}
    \dd{s}^2 &\simeq - \mathrm{e}^{-2M/R} \dd{t}^2 \notag \\[5pt]
    &+ \left\{ 2 M \left[   \mathrm{e}^{-2M/R} + \cos \theta  \sinh \left(\frac{2 M \cos \theta }{R} \right)-\cosh \left(\frac{2 M \cos \theta }{R}\right) \right] \left( \frac{a}{M} \right) \right\}  \dd{t} \dd{\phi} \notag \\[5pt]
    &+ \mathrm{e}^{ \left( 2 -M \sin^2 \theta /R \right) (M/R) }  \left( \dd{R}^2 + R^2 \dd{\theta}^2 \right) + \mathrm{e}^{2M/R} R^2 \sin^2 \theta  \dd{\phi}^2. \label{eq:slow_rot_met}
\end{align}
It can be seen that, at this order, the rotation contributes only to the $t\phi$ component of the metric, while the other components coincide with those of the static CC spacetime. Note that the static CC spacetime is obviously recovered for $a = 0$.

It should also be noted that a slowly rotating CC solution has been obtained in the previous work~\cite{Montero-Camacho:2014bza} as one of the possible solutions of the field equations in the weak-field and slow-rotation approximations. The slowly rotating solution~\eqref{eq:slow_rot_met}, which is derived from our new exact solution without the weak-field approximation, is not exactly the same as that in Ref.~\cite{Montero-Camacho:2014bza}, but the two solutions coincide in the weak-field approximation to the second order in $M/R$. This is because the slowly rotating solution obtained in Ref.~\cite{Montero-Camacho:2014bza} is correct only up to $\mathcal{O}(M^{3}, a^{2})$. To see this, let us compare the $t\phi$ components of the two solutions. At the zeroth order in $a/M$, both solutions reduce to the static CC solution, and the coordinate transformation that connects these zeroth-order solutions is given by $R \sin \theta = \sqrt{r^2-2Mr} \sin \tilde{\theta}$ and $R \cos \theta = (r-M) \cos \tilde{\theta}$, where $r$ and $\tilde{\theta}$ (with a tilde to distinguish it from our $\theta$) are the radial and polar coordinates in Ref.~\cite{Montero-Camacho:2014bza}. Under this transformation, the $t\phi$ component of the solution in Ref.~\cite{Montero-Camacho:2014bza} is given by $g_{t\phi} = - 8 a M R^2 \sin^2 \theta / \left[ ( 2M + d_{+} + d_{-} ) \left( R^2 - M^2 + d_{+} d_{-} \right) \right]$, where $d_{\pm} := \sqrt{R^2 + M^2 \pm 2 M R \cos \theta}$. Subtracting this from the $t\phi$ component of Eq.~\eqref{eq:slow_rot_met} gives $ (a/3) \sin^2 \theta (5 \cos^2 \theta -1 ) (M^3/R^3) + \mathcal{O} \left( M^4/R^4 \right) $, which implies that the two slowly rotating solutions coincide to the second order in $M/R$ and differ only at higher orders.

\section{Basic properties} \label{sec:BP}
In this section, we investigate the basic properties of the new rotating CC spacetime. We examine its asymptotic behavior, singularities, ergosurfaces, the ergoregion, and the absence of a Killing horizon, and then present its relativistic multipole moments.

\subsection{Asymptotic behavior and the ADM mass and angular momentum}
Let us first investigate the asymptotic behavior. In the asymptotic region $R/M \gg 1$, the new rotating CC solution, which is given by Eqs.~\eqref{eq:newmet_sc}--\eqref{eq:new_rot_CC_met_paras}, can be expressed as
\begin{align}
    \dd{s}^2 \approx -\left( 1 - \frac{2M}{R} \right) \dd{t}^2 - \frac{4 a M \sin^2 \theta}{R}  \dd{t} \dd{\phi} + \left( 1 + \frac{2M}{R} \right) \left( \dd{R}^2 + R^2 \dd{\Omega}^2 \right),
\end{align}
where $\dd{\Omega}^2 = \dd{\theta}^2 + \sin^2 \theta \dd{\phi}^2$. From this, we can find that $M$ is the ADM mass and the angular momentum is given by $J = a M$ (see e.g.,~\cite{Poisson:2009pwt}).

\subsection{Kretschmann invariant and singularities} \label{sec:K_I}
In this subsection, we investigate the singularities of the new rotating CC spacetime by using the Kretschmann invariant $K := R_{\mu \nu \rho \sigma} R^{\mu \nu \rho \sigma}$. Since the new solution is Ricci-flat, $K$ coincides with the square of the Weyl tensor and can be calculated efficiently by using the Weyl scalars in the Newman--Penrose formalism~\cite{Newman:1961qr,Chandrasekhar:1985kt}. The detailed procedure is presented in Appendix~\ref{app:KI}. Although the exact form of $K$ can be obtained analytically, its full expression is extremely lengthy. Now, we analytically evaluate $K$ on the equatorial plane and on the symmetry axis, while its behavior at general angles is investigated numerically (see Fig.~\ref{fig:KIPlotfig}).

\subsubsection{On the equatorial plane}
First, let us consider the equatorial plane, $\theta = \pi/2$, on which $R = \rho$. In this case, the Kretschmann invariant reduces to the following exact form:
\begin{align}
    K_\text{ep} &= \frac{16 \mathrm{e}^{2 k (k-2 R )/R^2} }{\Delta^6 R^2} \notag \\
    &\quad \quad \times \Bigl\{ 3 R^2 \left[ k^2 m (k-2 R ) + R^2 (k+m) (R -k)\right]^2 + \Delta^2 k^4 \left(k^2 -3 k R +3 R^2 \right) \notag \\
    &\quad \quad \quad \quad + 3 \Delta  k^3 m R^2 \left(2 k^2-5 k R + 4 R^2 \right) \Bigr\}, \label{eq:K_ep}
\end{align}
where $\Delta := R^2 + m (R - k)$. Expanding Eq.~\eqref{eq:K_ep} around $R = 0$, we obtain
\begin{align}
    K_\text{ep} = \frac{16 k^2}{m^4 R^2} \exp \left( \frac{2k^2}{R^2} - \frac{4k}{R} \right) \left[ 1  + \frac{R}{k} + 2 \left(\frac{2k}{m}-1 \right) \frac{R^2}{k^2}  + \mathcal{O}\left( \frac{R^3}{k^3} \right)  \right]. \label{eq:K_ep_exp}
\end{align}
This shows that $K_\text{ep}$ diverges exponentially as $R \to 0$, and therefore there is a singularity at the center, $R=0$. We refer to it as the central singularity.

Note also that $\Delta$ can be factorized as $\Delta = (R - R_\text{s})(R + R_\text{s} + m)$, where
\begin{equation}
    R_\text{s} := \frac{\sqrt{m^2+4mk}-m}{2} \label{eq:singular_R_s}
\end{equation}
is the positive root of $\Delta = 0$. Since $\Delta^6$ appears in the denominator of Eq.~\eqref{eq:K_ep} while the numerator remains non-zero at $R = R_\text{s}$, the Kretschmann invariant diverges there. Expanding Eq.~\eqref{eq:K_ep} around $R = R_\text{s}$ on the equatorial plane, we find
\begin{align}
    K_\text{s} = \frac{48 R_\text{s}^6 }{(m+2 R_\text{s})^4 } \exp \left[ 2 \left( \frac{ R_\text{s}^2}{m^2} -1 \right) \right]  \frac{1}{(R -R_\text{s} )^6} + \mathcal{O} \left[ \frac{1}{(R -R_\text{s} )^5} \right], \label{eq:K_rs} 
\end{align}
where we have used $R_\text{s}^2 + m R_\text{s} - m k = 0$. Since $K$ diverges as $(R - R_\text{s})^{-6}$ toward the point $(R, \theta) = (R_\text{s}, \pi/2)$, this point is also a singularity. By axial symmetry, this singularity in the meridional plane forms a ring, and hence we refer to it as the ring singularity.

Strictly speaking, to show that the central and ring singularities are genuine curvature singularities, we need more detailed analyses, which are left for future work.

\subsubsection{On the axis}
Next, let us consider the symmetry axis. As mentioned in Sec.~\ref{sec:NRCCS}, since the new rotating CC spacetime has $\mathbb{Z}_2$ symmetry, it is sufficient to consider the upper half of the axis (i.e.,~$\theta = 0$), on which $R = z$. On the axis, the Kretschmann invariant is given by
\begin{align}
    K_\text{axis} = \frac{ 12 \left[ ( D W + T U)^2 - ( D U - T W )^2 \right] }{R^4 \left[ (R + m)^2 + m^2 \mathrm{e}^{-4k/R} \right]^6}, 
\end{align}
where
\begin{align}
    U &:= m \left[ R^2 - \mathrm{e}^{-4k/R} \left(2 k^2-2 k R+R^2\right)\right], \\[8pt]
    W &:= 2 \mathrm{e}^{-2k/R} \left[ k^2 m + R ( k + m ) ( k - R ) \right], \\[8pt]
    D &:= (R + m) \left[ (R + m)^2-3 m^2 \mathrm{e}^{-4k/R} \right], \\[8pt]
    T &:= m \mathrm{e}^{-2k/R} \left[ 3 (R + m)^2 - m^2 \mathrm{e}^{-4k/R} \right].
\end{align}
For $0 < a < M$ (i.e., $k > 0$ and $m>0$), taking the limit $R \to 0$ along the axis, we obtain
\begin{align}
    K_\text{axis} \to -\frac{12}{m^4}. \label{eq:K_axis_lim}
\end{align}
That is to say, the Kretschmann invariant remains finite when the center is approached along the symmetry axis, in contrast to the exponential divergence on the equatorial plane~\eqref{eq:K_ep_exp}. This means that the behavior of the Kretschmann invariant near the center depends on the direction of approach, i.e., the center is a so-called \textit{directional singularity}~\cite{Taylor:2005fz}. Such a directional behavior of the central singularity has also been found in the static CC spacetime~\cite{Scott_Szekeres_I,Scott_Szekeres_II,Scott:1991thesis}.

\subsubsection{For general angles}
Finally, let us investigate the behavior of the Kretschmann invariant near the center at general angles. As mentioned at the beginning of this subsection, the full expression of $K$ is extremely lengthy, which makes its analytic evaluation at general angles impractical. We therefore evaluate $K$ numerically.

\begin{figure}[hbtp]
  \centering
  \includegraphics[scale=1.3]{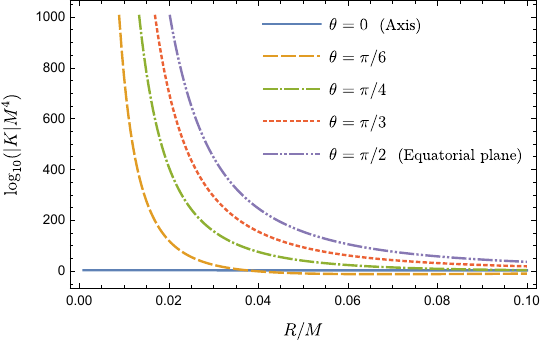}
  \caption{The behavior of the Kretschmann invariant near the center as a function of $R/M$ for $\theta = 0$ (axis), $\pi/6$, $\pi/4$, $\pi/3$, and $\pi/2$ (equatorial plane). The vertical axis shows $\log_{10}(|K| M^4)$. The rotation parameter is fixed to be $a/M = 1/2$ as an example. It can be seen that $K$ diverges as $R \to 0$ except on the axis, where $K$ approaches the finite value $-12/m^4$. The closer $\theta$ is to $\pi/2$, the larger the value of $R$ at which $K$ starts to increase rapidly. This direction-dependent behavior shows that the center is a directional singularity.}
  \label{fig:KIPlotfig}
\end{figure}

Figure~\ref{fig:KIPlotfig} shows the numerically evaluated $\log_{10}(|K| M^4)$ as a function of $R/M$ for $\theta = 0$, $\pi/6$, $\pi/4$, $\pi/3$, and $\pi/2$ with $a/M = 1/2$. Note that it is sufficient to consider $0 \leq \theta \leq \pi/2$ because of the $\mathbb{Z}_2$ symmetry. We can see that $K$ diverges as $R \to 0$ for all angles except $\theta = 0$, whereas it remains finite on the axis as shown in Eq.~\eqref{eq:K_axis_lim}. As can be seen from Fig.~\ref{fig:KIPlotfig}, the degree of divergence depends on the angle $\theta$: the closer $\theta$ is to $\pi/2$, the larger the value of $R$ at which $K$ starts to increase rapidly, and $K$ diverges most rapidly on the equatorial plane.

\subsection{Ergosurfaces and the ergoregion} \label{subsec:SLS}
The ergoregion is the region in which the stationary Killing vector $t^\mu =(\partial/\partial t)^{\mu}$ is spacelike (i.e.,~$g_{tt}>0$). Its boundary in the regular part of the spacetime is the ergosurface (static limit surface), where the Killing vector $t^\mu$ is null (i.e.,~$g_{tt}=0$). We consider $R>0$ and $0<a<M$ because $R=0$ is the central singularity (see Sec.~\ref{sec:K_I}), and the cases $a=0$ and $a=M$ reduce to the static CC spacetime, which has no ergoregion, and the extremal Kerr spacetime, whose ergosurface is well known, respectively. From Eqs.~\eqref{eq:newmet_rc} and~\eqref{eq:f}, $g_{tt}=0$ is equivalent to $N=0$ wherever the denominator of $f$ is non-zero, i.e., $(P + m/R)^{2} + (m H/R)^2 \neq 0$. In the following, we first solve $N=0$ to obtain two branches, which are candidates for the ergosurfaces, and determine the ergoregion. We then examine the points where the denominator of $f$ vanishes, which turn out to be the ring singularity found in Sec.~\ref{sec:K_I}, and confirm that the two branches are indeed ergosurfaces, except at the ring singularity. Finally, we plot the ergosurfaces in the meridional plane.

We first determine where $N$ vanishes. Setting $N=0$, we obtain
\begin{align}
     1 - \frac{m k}{R^2} \sin^2 \theta \pm \frac{m}{R} \sin \theta \cosh \left( \frac{2 k \cos \theta}{R} \right) = 0. \label{eq:N0_eq_1}
\end{align}
To solve this explicitly, let us introduce the coordinates $(u,v)$ as
\begin{align}
    u = \frac{ m \sin \theta}{R}, \quad v = \frac{ m \cos \theta}{R},
    \label{eq:uvRtheta}
\end{align}
where $u \geq 0$ and $-\infty < v < \infty$. In terms of these coordinates, we can rewrite Eq.~\eqref{eq:N0_eq_1} as
\begin{align}
    \beta u^2 \mp \cosh \left( 2 \beta v \right) u - 1 = 0,
\end{align}
where $\beta := k/m > 0$ for $0<a<M$. Each of the two quadratic equations for $u$ has one positive root and one negative root. Since $u\geq0$, we retain the positive root of each equation and obtain
\begin{align}
    u_{\pm}(v) = \frac{\pm \cosh \left( 2 \beta v \right) + \sqrt{\cosh^2 \left( 2 \beta v \right) + 4 \beta} }{2\beta}. \label{eq:u_pm}
\end{align}

Let us next see which of the two branches lies inside the other. Since $0<u_{-}<u_{+}$ and $u_{+}u_{-}=1/\beta$, we have $u_{-}<1/\sqrt{\beta}<u_{+}$. Recalling Eq.~\eqref{eq:uvRtheta}, we find that the $u_+$ branch lies in the region $R<\sqrt{mk}\,\sin\theta$, whereas the $u_-$ branch lies in $R>\sqrt{mk}\,\sin\theta$. Therefore, we refer to the $u_{+}$ and $u_{-}$ branches as the inner and outer branches, respectively.

Here, let us find the ergoregion. At fixed $v$, $N=(1-\beta u^2)^2-u^2\cosh^2(2\beta v)$ factorizes as
\begin{equation}
    N = \beta^2 \left[ u^2-u_-^2(v) \right] \left[ u^2-u_+^2(v) \right]. \label{eq:N_factorize}
\end{equation}
Taking $u \geq 0$ and $u_{+} > u_{-}$ into account, from Eq.~\eqref{eq:N_factorize}, we find that $N<0$ in the region $u_{-}(v) < u < u_{+}(v)$ between the two branches. Therefore, this region corresponds to the ergoregion, where $g_{tt}>0$ wherever the denominator of $f$ is non-zero.

We next examine where the denominator of $f$ vanishes. The denominator $(P+m/R)^2+(mH/R)^2$ vanishes only if $P+m/R=0$ and $H=0$ simultaneously. The first condition gives $(k/R) \sin^2 \theta=1+R/m>1$. For $\theta \ne \pi/2$, $H=0$ implies $\cos\theta = \tanh S$, where $S=2k \cos \theta/R \ne 0$. Therefore, we obtain
\begin{equation}
    \frac{k}{R}\sin^2\theta
    =\frac{S(1-\tanh^2 S)}{2\tanh S}
    =\frac{S}{\sinh(2S)}<\frac{1}{2},
\end{equation}
which is incompatible with the first condition. Thus, the two conditions can hold simultaneously only on the equatorial plane ($\theta = \pi/2$). On the equatorial plane, $H=0$ is trivially satisfied, and $P+m/R=0$ reduces to $\Delta = R^2+mR-mk=0$, whose positive root $R=R_\text{s}$ is given by Eq.~\eqref{eq:singular_R_s}. Hence, in the meridional plane, the denominator of $f$ vanishes only at the ring singularity $(R,\theta)=(R_\text{s},\pi/2)$.

Let us now see how $g_{tt}$ behaves at the ring singularity $(R,\theta)=(R_\text{s},\pi/2)$. Since $N=P^2-(m/R)^2$ also vanishes there, $g_{tt}$ takes the indeterminate form $0/0$. Canceling the common factor $P+m/R$, we obtain
\begin{equation}
    \left. g_{tt} \right|_{\theta=\pi/2}
    = - \mathrm{e}^{-2k/R}\frac{R^2-mR-mk}{R^2+mR-mk}.
\end{equation}
At $R=R_\text{s}$, the denominator vanishes, whereas the numerator is non-zero, so that $g_{tt}$ diverges. As shown in Eq.~\eqref{eq:K_rs}, the Kretschmann invariant also diverges at the ring singularity. 

Next, let us examine where the inner and outer branches intersect the equatorial plane, in order to see whether they pass through the ring singularity. On the equatorial plane, we have $v=0$ and $R=m/u$. Therefore, the inner and outer branches intersect the equatorial plane at $R_\text{inner}=m/u_+(0)$ and $R_\text{outer}=m/u_-(0)$, respectively. Setting $v=0$ in Eq.~\eqref{eq:u_pm}, we have
\begin{equation}
    u_\pm(0) = \frac{\pm 1 + \sqrt{1+4\beta}}{2\beta},
\end{equation}
and hence, using $\beta = k/m$, we obtain
\begin{equation}
    R_\text{inner} = \frac{m}{u_+(0)} = R_\text{s}, \quad R_\text{outer} = \frac{m}{u_-(0)} = R_\text{s} + m.
\end{equation}
Hence, as $v \to 0$, the inner branch approaches the ring singularity at $(R,\theta)=(R_\text{s},\pi/2)$. The ring itself is excluded from the branch because the solution is undefined there. On the other hand, since $R_\text{outer} \neq R_\text{s}$, the outer branch does not pass through the ring singularity, and hence the denominator of $f$ does not vanish anywhere on it. Thus, the outer branch of $N=0$ is a regular ergosurface for $R>0$, whereas the inner branch is an ergosurface except at the ring singularity. Hereafter, we refer to these branches as the outer and inner ergosurfaces, respectively.

To plot the ergosurfaces in the meridional plane, we use the Weyl canonical coordinates $\rho = R \sin \theta$ and $z = R \cos \theta$~[Eq.~\eqref{eq:WLP_ct}]. Since $u^2+v^2=m^2/R^2$, the inverse transformation, $(u,v)\to (\rho,z)$, reads $\rho = mu/(u^2+v^2)$ and $z = mv/(u^2+v^2)$. Substituting $u=u_\pm(v)$ into them gives the parametric curves
\begin{equation}
    \rho_\pm(v) = \frac{m  u_\pm(v)}{u_\pm(v)^2+v^2}, \quad z_\pm(v) = \frac{m v}{u_\pm(v)^2+v^2},
\end{equation}
respectively. As $v$ varies from $-\infty$ to $\infty$, these curves trace the inner ergosurface ($u_+$) and the outer ergosurface ($u_-$). Note that both ergosurfaces approach the central singularity $(\rho,z)=(0,0)$ as $|v| \to \infty$.

\begin{figure}[hbtp]
  \centering
  \includegraphics[scale=1]{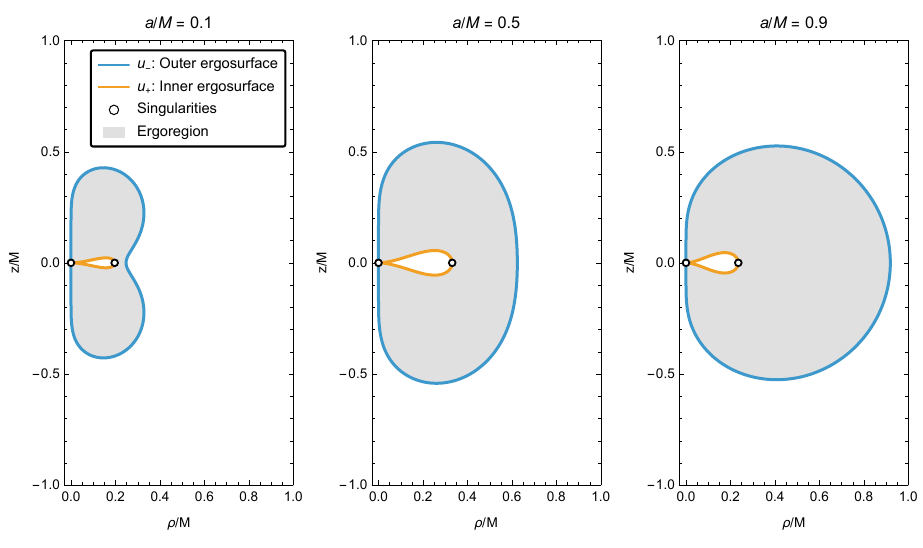}
  \caption{Ergosurfaces and ergoregion in the $(\rho/M,z/M)$ plane for $a/M=0.1$, $0.5$, and $0.9$ (from left to right). The blue and orange curves show the outer and inner ergosurfaces, respectively, and the gray shading indicates the ergoregion ($g_{tt}>0$). The open circles mark the central singularity at $(\rho,z)=(0,0)$ and the ring singularity at $(\rho,z)=(R_\text{s},0)$.}
  \label{fig:static_limit_surfaces}
\end{figure}

Figure~\ref{fig:static_limit_surfaces} shows the resulting meridional sections for $a/M=0.1$, $0.5$, and $0.9$. For $a/M=0.1$, the outer ergosurface is dented inward near the equatorial plane. As the rotation increases, this inward dent turns into an outward bulge, so that the outer ergosurface is convex near the equatorial plane for $a/M=0.5$ and $0.9$.

\subsection{Absence of Killing horizon}
In this subsection, we show that the new rotating CC spacetime does not have a Killing horizon (see e.g.,~\cite{Carroll:2004st}) in the region off the symmetry axis ($R>0$ and $0<\theta<\pi$). To this end, let us consider the Killing vector
\begin{align}
    \xi^\mu = t^\mu + \Omega \phi^\mu = \left( 1, 0, 0, \Omega \right),
\end{align}
where $\Omega$ is a constant and $t^\mu=(\partial/\partial t)^{\mu}$ and $\phi^\mu=(\partial/\partial \phi)^{\mu}$ are the Killing vectors along the $t$ and $\phi$ directions, respectively, associated with the stationarity and axisymmetry of the spacetime. The squared norm of $\xi^\mu$ is calculated as
\begin{align}
    \xi^{\mu} \xi_{\mu} = g_{tt} + 2 \Omega g_{t\phi} + \Omega^2 g_{\phi \phi} =: \Phi(R, \theta).
\end{align}
The hypersurface on which the Killing vector $\xi^\mu$ becomes null is defined by $\Phi(R,\theta)=0$. We denote this hypersurface by $\Xi$ hereafter. If $\Xi$ were a null hypersurface and $\xi^\mu$ were normal to it, $\Xi$ would be a Killing horizon generated by $\xi^\mu$.

Since $\Phi$ depends only on $R$ and $\theta$, both $t^\mu$ and $\phi^\mu$ are tangent to $\Xi$. Therefore, their linear combination $\xi^\mu$ is also tangent to $\Xi$. If $\Xi$ were a Killing horizon, $\xi^\mu$ would also be normal to $\Xi$~\cite{Carroll:2004st}, and therefore $\xi^\mu$ would be orthogonal to $\phi^\mu$, which is also tangent to $\Xi$. However, for the present solution, we find on $\Xi$ that
\begin{align}
    \left( \xi_\mu \phi^\mu \right)^2 &= \left( g_{t \phi} + \Omega g_{\phi \phi} \right)^2  \\[8pt]
    &= \left( g_{t\phi}^2 - g_{tt} g_{\phi \phi} \right) + \Phi g_{\phi \phi} \\[8pt]
    &= R^2 \sin^2 \theta > 0.
\end{align}
Note that we have used $g_{t\phi}^2 - g_{tt} g_{\phi \phi} = R^2 \sin^2 \theta$. Thus, $\xi^\mu$ cannot be normal to $\Xi$, so $\Xi$ cannot be a Killing horizon. Therefore, there is no Killing horizon generated by $\xi^\mu$ in the region off the symmetry axis.

For a stationary, axisymmetric, and asymptotically flat spacetime, if 2-planes spanned by the time-translational Killing vector $t^{\mu}$ and the rotational Killing vector $\phi^{\mu}$ are orthogonal to a family of two-dimensional surfaces, which is the case for the new rotating CC solution with the metric~\eqref{eq:newmet_sc}, the event horizon is a Killing horizon of a linear combination of $t^\mu$ and $\phi^\mu$~\cite{Carroll:2004st,Wald:1999vt}. Therefore, the absence of a Killing horizon shown above implies that, for $0 \leq a < M$, the new rotating CC spacetime has no event horizon off the symmetry axis, and hence its singularities are naked.

\subsection{Relativistic multipole moments}
In this subsection, we present the relativistic multipole moments~\cite{Geroch:1970cd,Hansen:1974zz}, which are coordinate-invariant quantities characterizing stationary, asymptotically flat spacetimes. For the new rotating CC spacetime, they are calculated to give
\begin{align}
    M_0^{(\text{NRCC})} &= m + k = M, \\[8pt]
    M_2^{(\text{NRCC})} &= - \left( m^3 + 3 m^2 k + m k^2 + \frac{1}{3} k^3 \right), \\[8pt]
    J_1^{(\text{NRCC})} &= m(m+2k) = a M, \\[8pt]
    J_3^{(\text{NRCC})} &= -m \left( m^3 + 4 m^2 k + 3 m k^2 + \frac{2}{3} k^3 \right),
\end{align}
where $m=M-k$ and $k=\sqrt{M(M-a)}$. The detailed procedures for obtaining these are summarized in Appendix~\ref{ap:R_M_M}. Note that these multipole moments can also be obtained from those of the $\delta$-Kerr spacetime by taking the same limit as that used to derive the new solution (see Appendix~\ref{ap:R_M_M}).

Furthermore, by comparing the multipole moments at the same mass and angular momentum, we find that, for $0 < a < M$, the mass quadrupole moment of the new solution differs from those of the rotating CC solutions obtained by Cosgrove~\cite{Cosgrove:1977b} and Hern\'{a}ndez-Pastora~et~al.~\cite{Hernandez1993}. Since the multipole moments are coordinate-invariant quantities, this shows that the new solution is different from these previous solutions (see Appendix~\ref{ap:R_M_M} for details).

\section{Summary and conclusions}\label{sec:sum_con}
In this paper, we have presented a new rotating generalization of the CC spacetime, which is an exact, asymptotically flat, stationary, and axisymmetric vacuum solution of Einstein's equation. In Sec.~\ref{sec:NRCCS}, we have explicitly presented the solution of the new rotating CC spacetime in two coordinate systems: the spherical coordinates $(t, R, \theta, \phi)$ and the Weyl canonical coordinates $(t, \rho, z, \phi)$, in which the metric takes the WLP form. The new solution has been obtained as a limit of the $\delta$-Kerr spacetime, which is a rotating generalization of the ZV spacetime. We have also confirmed by direct computation that the obtained solution satisfies the vacuum Einstein's equation (see Appendix~\ref{app:dev}). The new spacetime is characterized by two parameters, the ADM mass $M$ and the angular momentum per unit mass $a = J/M$, where $0 \leq a \leq M$.

In Sec.~\ref{sec:cases}, we have considered several important limits of the new solution. The new solution reduces to the static CC spacetime for $a = 0$ and to the extremal Kerr spacetime for $a = M$. In other words, the new rotating CC spacetime interpolates between these two spacetimes. In the slow-rotation limit, the rotation contributes only to the $t\phi$ component of the metric at first order in $a/M$, and the resulting metric coincides with the slowly rotating CC solution obtained in a previous work~\cite{Montero-Camacho:2014bza} in the weak-field approximation to the second order in $M/R$.

In Sec.~\ref{sec:BP}, we have investigated the basic properties of the new spacetime. From the asymptotic behavior of the solution, we have confirmed that $M$ and $J = aM$ are the ADM mass and angular momentum, respectively. We have also examined the singularities by using the Kretschmann invariant $K$, which has been calculated with the Weyl scalars in the Newman--Penrose formalism (see Appendix~\ref{app:KI}). On the equatorial plane, $K$ diverges as $(k/R)^{2} \exp (2k^{2}/R^{2})$ toward the central singularity at $R = 0$, and it also diverges as $(R - R_\text{s})^{-6}$ toward the ring singularity at $R = R_\text{s}$. On the other hand, on the symmetry axis, $K$ approaches the finite value $-12/m^4$ as $R \to 0$ for $0 < a < M$. The numerical evaluation at general angles has shown that $K$ diverges as $R \to 0$ along any direction off the axis, and that the degree of divergence depends on $\theta$. This means that the central singularity of the new spacetime is a directional singularity, as in the static CC spacetime~\cite{Scott_Szekeres_I,Scott_Szekeres_II,Scott:1991thesis}.

For $0 < a < M$, the spacetime has the ergoregion bounded by the inner and outer ergosurfaces. The inner ergosurface approaches the ring singularity. Furthermore, we have shown that the spacetime does not have a Killing horizon in the region off the symmetry axis. Since the new rotating CC solution with the metric~\eqref{eq:newmet_sc} is stationary, axisymmetric, and asymptotically flat, and 2-planes spanned by Killing vectors $t^{\mu}$ and $\phi^{\mu}$ are orthogonal to a family of two-dimensional surfaces, an event horizon, if it exists, coincides with a Killing horizon~\cite{Carroll:2004st,Wald:1999vt}. Therefore, the absence of a Killing horizon implies that, for $0 \leq a < M$, the new spacetime has no event horizon, and its singularities are naked.

In addition, we have calculated the relativistic multipole moments of the new spacetime (see Appendix~\ref{ap:R_M_M}). The multipole moments reduce to those of the static CC and the extremal Kerr spacetimes for $a = 0$ and $a = M$, respectively. By comparing the multipole moments at the same mass and angular momentum, we have found that the mass quadrupole moment of the new solution differs from that of the rotating CC solution obtained by Hern\'{a}ndez-Pastora~et~al.~\cite{Hernandez1993}. Therefore, the new solution is different from the rotating CC solution of Ref.~\cite{Hernandez1993}. Similarly, we have also shown that the new solution differs from the rotating CC solution obtained by Cosgrove~\cite{Cosgrove:1977b} as a limit of the generalized Tomimatsu--Sato solutions~\cite{Cosgrove:1977a}.

The new rotating CC spacetime is an exact, asymptotically flat, and rotating vacuum solution that continuously connects the static CC spacetime and the extremal Kerr BH. Its properties, such as the multipole moments, differ from those of the Kerr BH, while its metric is much simpler than that of the $\delta$-Kerr spacetime and is thus easier to handle analytically. Therefore, the new solution may be useful as an alternative model of the external gravitational field of a rotating compact object other than the Kerr BH, for example, for the supermassive compact object at the center of our galaxy. For such applications, it would be interesting to investigate the geodesic motions of massive and massless particles in this spacetime and relativistic effects such as the periapsis shift, gravitational lensing, and shadows. Moreover, since the new spacetime has an ergoregion for $0 < a < M$, energy extraction via the Penrose process~\cite{Penrose:1969pc,Penrose:1971} is also of interest. In addition, the quasinormal modes of the new spacetime are worth investigating. Furthermore, since the new spacetime has naked singularities, it would be interesting to examine whether they can be removed by replacing the inner region containing them with a regular interior bounded by a thin shell of matter, as has been done for the CC and ZV spacetimes~\cite{Saito:2024hzc}. From a mathematical point of view, it would be interesting to generate other new exact solutions by using our new solution as a seed in solution-generating techniques (e.g., the Ehlers transformation~\cite{Ehlers:1957zz} and the Harrison transformation~\cite{Harrison:1968}). It would also be important to clarify the physical interpretation of the source and the global structure of the spacetime. These are left for future work.

\acknowledgments
The authors are grateful to T.~Igata, H.~Iizuka, T.~Takeuchi, and N.~Tsukamoto for their helpful comments. This work was supported by JSPS KAKENHI Grant Nos.~JP26K24543 (A.K.) and JP24K07027 (T.H.).

\renewcommand{\theequation}{A.\arabic{equation}}
\makeatletter
\@addtoreset{equation}{section}
\makeatother
\appendix
\section{Calculation of the Kretschmann invariant} \label{app:KI}
In this appendix, we show the detailed calculation of the Kretschmann invariant of the new rotating CC spacetime, which has been omitted in Sec.~\ref{sec:K_I}.

Since the new solution is Ricci-flat, the Riemann tensor $R_{\mu \nu \rho \sigma}$ coincides with the Weyl tensor $C_{\mu \nu \rho \sigma}$, and hence the Kretschmann invariant can be computed as
\begin{align}
    K := R_{\mu \nu \rho \sigma} R^{\mu \nu \rho \sigma} = C_{\mu \nu \rho \sigma} C^{\mu \nu \rho \sigma}.
\end{align}
Since directly computing all the components of the Weyl tensor is quite cumbersome, we instead make use of the Weyl scalars in the Newman--Penrose formalism~\cite{Newman:1961qr}, in terms of which the Kretschmann invariant can be rewritten as follows~\cite{Cherubini:2002gen}:
\begin{align}
    K = 16 \Re \left[ 3 \Psi_2^2 + \Psi_0 \Psi_4 - 4 \Psi_1 \Psi_3 \right], \label{eq:KI_W}
\end{align}
where we follow the conventions in~\cite{Chandrasekhar:1985kt}. Furthermore, for the solution given in Eq.~\eqref{eq:met_WLP_form}, the Weyl scalars are known to be expressed as follows~\cite{Brink:2009mt}:
\begin{align}
    \Psi_0 &= \frac{1}{2\mathcal{V}} \left( -2 \mathcal{M}_1^* \mathcal{M}_4^* + \mathcal{M}_3^* \mathcal{M}_4^* + 2 {\mathcal{M}_4^*}^2 + \mathcal{M}^*_{4, \zeta} \right), \label{eq:WS_0} \\[8pt]
    \Psi_2 &= \frac{1}{4\mathcal{V}} \left( \mathcal{M}_2^* \mathcal{M}_4 + \mathcal{M}_2 \mathcal{M}_4^* -2 \mathcal{M}_4 \mathcal{M}_4^* \right), \\[8pt]
    \Psi_4 &= \frac{1}{2\mathcal{V}} \left( -2 \mathcal{M}_1 \mathcal{M}_4 + \mathcal{M}_3 \mathcal{M}_4 + 2 \mathcal{M}_4^2 + \mathcal{M}_{4,\bar{\zeta}} \right), \\[8pt]
    \Psi_1 &= \Psi_3 = 0,
\end{align}
where $\mathcal{V} = \mathrm{e}^{2\gamma}/f$ and
\begin{align}
    \mathcal{M}_1 &= \partial_{\bar{\zeta}} \gamma, \quad \mathcal{M}_1^* = \partial_{\zeta} \gamma, \quad \mathcal{M}_2 = \mathcal{M}_2^* = \frac{1}{\rho}, \label{eq:KI_M_1} \\[8pt]
    \mathcal{M}_3 &= \frac{ \partial_{\bar{\zeta}} \mathcal{E}}{\mathcal{E} + \bar{\mathcal{E}}}, \quad \mathcal{M}_3^* = \frac{ \partial_{\zeta} \mathcal{E}}{\mathcal{E} + \bar{\mathcal{E}}}, \quad \mathcal{M}_4 = \frac{ \partial_{\bar{\zeta}} \bar{\mathcal{E}}}{\mathcal{E} + \bar{\mathcal{E}}}, \quad \mathcal{M}_4^* = \frac{ \partial_{\zeta} \bar{\mathcal{E}}}{\mathcal{E} + \bar{\mathcal{E}}}, \label{eq:KI_M_2}
\end{align}
with $\partial_\zeta := \partial_\rho - i \partial_z$ and $\partial_{\bar{\zeta}} := \partial_\rho + i \partial_z$, where $\mathcal{E}$ denotes the Ernst potential~\cite{Ernst:1968,Ernst:1967by}. Note that the bar denotes complex conjugation; however, the ``$*$'' operation does not denote simple complex conjugation. 

To evaluate Eqs.~\eqref{eq:KI_M_1}--\eqref{eq:KI_M_2}, we first derive the Ernst potential of the new rotating CC spacetime. To begin with, the twist potential of the new solution is given by
\begin{align}
    \chi = -\frac{ 2 m \mathrm{e}^{-2k/R}  \left[ P R \sinh S + \left( m z/R \right) \cosh S \right] }{\left(P R + m \right)^2 + m^2 H^2},
\end{align}
which indeed satisfies the equations that the twist potential must obey:
\begin{align}
    \chi_{,\rho} = - \frac{f^2}{\rho} A_{,z}, \quad \chi_{,z} = \frac{f^2}{\rho} A_{,\rho}.
\end{align}
Therefore, the Ernst potential  is given by
\begin{align}
    \mathcal{E} &:= f + i \chi = \mathrm{e}^{-2k/R} \frac{P R - m \left( 1 + i H_{+} \right) }{P R + m \left( 1 - i H_{-} \right) }, \label{eq:RCC_ErnstP}
\end{align}
where we have defined
\begin{align}
    H_{\pm} &:= \cos \theta \cosh S \pm \sinh S, \quad \left( H_{-} = H \right).
\end{align}

By evaluating Eqs.~\eqref{eq:WS_0}--\eqref{eq:KI_M_2} with the Ernst potential~\eqref{eq:RCC_ErnstP} and the metric functions of the new solution given in Eqs.~\eqref{eq:S_f_WLP},~\eqref{eq:S_gamma_WLP}--\eqref{eq:NRCC_met_func_s_R}, and substituting the resulting Weyl scalars into Eq.~\eqref{eq:KI_W}, one can analytically obtain the exact form of the desired Kretschmann invariant. However, since the final expression is extremely lengthy and complicated, we omit its explicit form here.

We also confirm that the obtained final expression for the Kretschmann invariant of the new rotating CC solution reduces to that of the static CC spacetime for $a = 0$ (e.g.,~\cite{Barcelo:2024ioe}):
\begin{align}
    K^{(\text{SCC})} = \frac{16 M^2 \mathrm{e}^{ 2 M^2 \sin^2\theta/R^2 - 4M/R } }{R^{10}}  
    \left[ 3 R^2 (R - M)^2 + M^2 \sin^2\theta \left( 3R^2 - 3MR + M^2 \right) \right],
\end{align}
and to that of the extremal Kerr spacetime for $a = M$ (e.g.,~\cite{Semerak:2016gfz}):
\begin{align}
    K^{(\text{ex-Kerr})} = \frac{48 M^2 \left( r^2 - M^2 \cos^2\theta \right) \left[ \left( r^2 + M^2 \cos^2\theta \right)^2 - 16 M^2 r^2 \cos^2\theta \right]}{\left( r^2 + M^2 \cos^2\theta \right)^6},
\end{align}
where $r = R + M$.

\renewcommand{\theequation}{B.\arabic{equation}}
\makeatletter
\@addtoreset{equation}{section}
\makeatother
\section{Calculation of the relativistic multipole moments} \label{ap:R_M_M}
The relativistic and coordinate-invariant definitions of multipole moments in general relativity have been proposed by Geroch~\cite{Geroch:1970cd}, Hansen~\cite{Hansen:1974zz}, Thorne~\cite{Thorne:1980ru}, and Beig and Simon~\cite{Beig:1981}. Algorithms to calculate the multipole moments have also been developed, for example, by Fodor, Hoenselaers, and Perj\'{e}s~\cite{Fodor:1989}. In this appendix, we present the detailed calculation of the multipole moments of the new rotating CC spacetime using a method proposed by Hoenselaers~\cite{Hoenselaers:1986gcr} and summarized more practically by Quevedo~\cite{Quevedo:1989rfm}.

Let us start by considering the Ernst potential $\mathcal{E}$~\eqref{eq:RCC_ErnstP}, as well as a function $\xi$ defined using it:
\begin{align}
    \mathcal{E}(\rho,\tilde{z}) = \left. \mathcal{E} \right|_{z = 1/\tilde{z}}, \quad \xi(\rho,\tilde{z}) = \frac{1-\mathcal{E}(\rho,\tilde{z})}{1+\mathcal{E}(\rho,\tilde{z})},
\end{align}
where we have introduced the inverse Weyl coordinate as $\tilde{z}=1/z$. Hoenselaers showed that the mass multipole moments $M_n$ and the current multipole moments $J_n$ can be calculated
by
\begin{align}
    M_n = \Re \left[ m_n + d_n \right], \quad J_n = \Im \left[ m_n + d_n \right], \label{eq:M_J_MM}
\end{align}
where the first term $m_n$ can be obtained as
\begin{align}
    m_n = - \left. \frac{h_{n+1}}{(n+1)!} \right|_{\rho=0,\, \tilde{z}=0}, \label{eq:MM_mn}
\end{align}
with the simple recurrence formula for $h_n$:
\begin{align}
    h_1 = \frac{1}{2 \mathcal{E}} \dv{\mathcal{E}}{\tilde{z}}, \quad h_n = \dv{h_{n-1}}{\tilde{z}} + 2 \xi h_1 h_{n-1} \ \  (\text{for} \ \, n \geq 2). \label{eq:MM_hn}
\end{align}
The second term in Eq.~\eqref{eq:M_J_MM}, $d_n$, is given by $m_n$ and its complex conjugate $\bar{m}_n$; however, for $0 \leq n \leq 3$, $d_n$ is always zero (i.e., $d_0 = d_1 = d_2 = d_3 = 0$).

Calculating $m_n$ for $n=0$ to $n=3$ according to Eqs.~\eqref{eq:MM_mn} and~\eqref{eq:MM_hn} yields the following expressions:
\begin{align}
    m_0 &= m + k, \\[8pt]
    m_1 &= i m (m + 2 k), \\[8pt]
    m_2 &= - \left( m^3 + 3 m^2 k + m k^2 + \frac{1}{3} k^3 \right), \\[8pt]
    m_3 &= -i m \left( m^3 + 4 m^2 k + 3 m k^2 + \frac{2}{3} k^3    \right).
\end{align}
Combining these with Eq.~\eqref{eq:M_J_MM}, we finally obtain the relativistic multipole moments for the new rotating CC solution as follows:
\begin{align}
    M_0^{(\text{NRCC})} &= m + k = M, \label{eq:NRCC_MM_0} \\[8pt]
    M_2^{(\text{NRCC})} &= - \left( m^3 + 3 m^2 k + m k^2 + \frac{1}{3} k^3 \right) \label{eq:NRCC_MM_2_mk}\\[8pt]
    &= M \left[ M (M -2 a)   + \frac{4}{3} (a-M) \sqrt{M (M-a)} \right], \label{eq:NRCC_MM_2}\\[8pt]
    J_1^{(\text{NRCC})} &= m(m+2k) = a M, \\[8pt]
    J_3^{(\text{NRCC})} &= -m \left( m^3 + 4 m^2 k + 3 m k^2 + \frac{2}{3} k^3 \right) \\[8pt]
    &= \frac{1}{3} M^2 \left[ 8 M^2 -13 a M + 2 a^2 + 8 (a-M) \sqrt{M (M-a)} \right], \label{eq:NRCC_J3} 
\end{align}
where $m=M-k$ and $k=\sqrt{M(M-a)}$. Note that $M_1=M_3=J_0=J_2=0$.

Incidentally, these expressions can also be obtained by taking the limit $\sigma \to 0$ with $m$ and $k:=q\sigma$ held fixed in those of the $\delta$-Kerr spacetime~\cite{Toktarbay:2014yru}:
\begin{align}
    M_0^{(\delta\text{-Kerr})} &= m + \sigma q, \label{eq:RMM_del_Kerr_M0} \\[8pt]
    M_2^{(\delta\text{-Kerr})} &= \frac{7}{3} \sigma^3 q - \frac{1}{3} \sigma^3 q^3 + m \sigma^2 - m \sigma^2 q^2 - 3 m^2 \sigma q - m^3, \\[8pt]
    J_1^{(\delta\text{-Kerr})} &= m \bar{a} + 2 \bar{a} \sigma q, \\[8pt]
    J_3^{(\delta\text{-Kerr})} &= -\frac{1}{3} \bar{a} \left( -8 \sigma^3 q + 2 \sigma^3 q^3 -3 m \sigma^2 + 9 m \sigma^2 q^2 + 12 m^2 \sigma q + 3 m^3 \right). \label{eq:RMM_del_Kerr_J3}
\end{align}

The expressions for the relativistic multipole moments of the new solution, given by Eqs.~\eqref{eq:NRCC_MM_0}--\eqref{eq:NRCC_J3}, reduce to those of the static CC spacetime (see e.g.,~\cite{Katsumata:2025jrf}) for $a = 0$ (i.e., $k = M$ and $m = 0$):
\begin{align}
    M_0^{(\text{SCC})} = M, \quad M_2^{(\text{SCC})} = -M^3/3, \quad J_1^{(\text{SCC})} = J_3^{(\text{SCC})} = 0, \label{eq:RMM_SCC}
\end{align}
and to those of the extremal Kerr spacetime (e.g.,~\cite{Toktarbay:2014yru}) for $a = M$ (i.e., $k = 0$ and $m = M$):
\begin{align}
    M_0^{(\text{ex-Kerr})} = M, \quad M_2^{(\text{ex-Kerr})} = -M^3, \quad J_1^{(\text{ex-Kerr})} = M^2, \quad J_3^{(\text{ex-Kerr})} = -M^4. \label{eq:RMM_EKerr}
\end{align}

Here, let us compare the multipole moments of our solution with those of the rotating CC solution obtained by Hern\'{a}ndez-Pastora~et~al.~\cite{Hernandez1993} (see also~\cite{Bini:2005dy}). For the latter solution, the first four non-vanishing relativistic multipole moments are given as follows:
\begin{align}
    M_0^{(\text{RCC,~Hern\'{a}ndez})} &= \frac{\tilde{k}(1-3\tilde{\alpha}^2)}{1-\tilde{\alpha}^2}, \\[8pt]
    M_2^{(\text{RCC,~Hern\'{a}ndez})} &= -\frac{\tilde{k}^3 (1+33\tilde{\alpha}^2-33 \tilde{\alpha}^4-25 \tilde{\alpha}^6)}{3(1-\tilde{\alpha}^2)^3}, \label{eq:PW_NRCC_MM_2} \\[8pt]
    J_1^{(\text{RCC,~Hern\'{a}ndez})} &= \frac{2\tilde{\alpha} \tilde{k}^2 (3-5\tilde{\alpha}^2)}{(1-\tilde{\alpha}^2)^2}, \\[8pt]
    J_3^{(\text{RCC,~Hern\'{a}ndez})} &= \frac{4\tilde{\alpha} \tilde{k}^4(5-21\tilde{\alpha}^2-3\tilde{\alpha}^4+31\tilde{\alpha}^6)}{3(1-\tilde{\alpha}^2)^4},
\end{align}
where $\tilde{k}$ and $\tilde{\alpha}$ are the parameters of that solution, and $\tilde{k}$ is distinct from our parameter $k$. To compare the two solutions at the same mass and angular momentum, we match their mass monopoles $M_0$ and current dipoles $J_1$. This determines $k$ and $m$ in terms of $\tilde{k}$ and $\tilde{\alpha}$. Substituting these relations into our expression for the mass quadrupole $M_2$~\eqref{eq:NRCC_MM_2_mk}, we find that it differs from that of the previous solution~\eqref{eq:PW_NRCC_MM_2}. This difference in invariant multipole moments establishes that the two families of rotating CC solutions are inequivalent.

Furthermore, let us consider another rotating CC solution, which has been obtained by Cosgrove~\cite{Cosgrove:1977b} as a limit of the generalized Tomimatsu--Sato solutions~\cite{Cosgrove:1977a}. Cosgrove's rotating CC solution is characterized by two parameters, $\hat{m}$ and $\hat{q}$. Here, we put hats on these parameters to distinguish them from the parameters of our new rotating CC solution and those of the $\delta$-Kerr spacetime. This solution reduces to the static CC spacetime for $\hat{q} = 0$ and to the extremal Kerr spacetime for $\hat{q} = \pm 1$~\cite{Cosgrove:1977b}. In this sense, Cosgrove's solution is similar to our new solution, which also includes the static CC and the extremal Kerr spacetimes as special cases. However, the two solutions are different from each other. In fact, the mass, the angular momentum, and the mass quadrupole moment of Cosgrove's solution are given as follows~\cite{Cosgrove:1977b}:
\begin{align}
    M_0^{(\text{RCC,~Cosgrove})} &= \hat{m}, \\[8pt]
    M_2^{(\text{RCC,~Cosgrove})} &= -\frac{1}{3} \hat{m}^3 \left( 1 + 2 \hat{q}^2 \right), \label{eq:Cos_MM_2} \\[8pt]
    J_1^{(\text{RCC,~Cosgrove})} &= \hat{m}^2 \hat{q}.
\end{align}
Note that the sign of $M_2^{(\text{RCC,~Cosgrove})}$ is opposite to that in Ref.~\cite{Cosgrove:1977b} because of the difference in the sign convention. It can be seen that these multipole moments reduce to those of the static CC spacetime~\eqref{eq:RMM_SCC} for $\hat{q} = 0$ and to the corresponding ones of the extremal Kerr spacetime~\eqref{eq:RMM_EKerr} for $\hat{q} = \pm 1$ (with the direction of rotation reversed for $\hat{q} = -1$).

Let us suppose that these multipole moments coincide with those of our new solution, given by Eqs.~\eqref{eq:NRCC_MM_0}--\eqref{eq:NRCC_J3}. Then, comparing the mass monopoles and the current dipoles, we have $\hat{m} = M$ and $\hat{q} = a/M$. Substituting these into Eq.~\eqref{eq:Cos_MM_2}, we obtain $M_2^{(\text{RCC,~Cosgrove})} = -M (M^2 + 2a^2)/3$, which should be compared to $M_2^{(\text{NRCC})}$ in Eq.~\eqref{eq:NRCC_MM_2}. After some simplification, we find
\begin{align}
    M_2^{(\text{NRCC})} - M_2^{(\text{RCC,~Cosgrove})} = \frac{2}{3} (M - a) \left[ M - \sqrt{M(M-a)} \right]^2, \label{eq:M2_diff_Cos}
\end{align}
which vanishes only for $a = 0$ and $a = M$. Therefore, the mass quadrupole moments of the two solutions do not coincide, except in the non-rotating and extremally rotating cases. Since the relativistic multipole moments are coordinate-invariant quantities, this shows that our new solution is different from Cosgrove's rotating CC solution for $0 < a < M$.

\renewcommand{\theequation}{C.\arabic{equation}}
\makeatletter
\@addtoreset{equation}{section}
\makeatother
\section{Derivation of the new rotating Chazy--Curzon spacetime} \label{app:dev}
In this appendix, we present the detailed derivation of the new rotating CC spacetime, which has been omitted in Sec.~\ref{sec:NRCCS}. The new solution is obtained as a limit of the $\delta$-Kerr spacetime, which is a stationary, axisymmetric, and asymptotically flat exact vacuum solution and a rotating generalization of the ZV spacetime.

\subsection{\texorpdfstring{$\delta$}{δ}-Kerr solution}
We first briefly review the $\delta$-Kerr solution, which serves as the starting point of our derivation. Since the limiting procedure described in the next subsection requires the explicit forms of all the metric functions, we summarize them here. In Boyer--Lindquist-like coordinates, $(t, r, \theta, \phi)$, its line element is given as follows~\cite{Allahyari:2019umx}:
\begin{align}
    \dd{s}^2 &= -F \dd{t}^2 - 2 F \omega \dd{t} \dd{\phi} + \frac{\mathrm{e}^{2\gamma}}{F} \frac{\mathbb{B}}{\mathbb{A}} \dd{r}^2 + \frac{\mathrm{e}^{2\gamma}}{F} \mathbb{B} \, r^2 \dd{\theta}^2 + \left( \frac{\mathbb{A}}{F} r^2 \sin^2 \theta - F \omega^2 \right) \dd{\phi}^2,
\end{align}
where 
\begin{align}
    \mathbb{A} &= 1 - \frac{2m}{r} + \frac{\bar{a}^2}{r^2}, \quad \mathbb{B} = \mathbb{A} + \frac{\sigma^2 \sin^2 \theta}{r^2}, \quad F = \frac{\mathcal{A}}{\mathcal{B}}, \\[8pt]
    \omega &= - 2 \left( \bar{a} - \sigma \frac{\mathcal{C}}{\mathcal{A}} \right), \quad \mathrm{e}^{2\gamma} = \frac{1}{4} \left( 1 + \frac{m}{\sigma} \right)^2 \frac{\mathcal{A}}{(x^2 -1 )^\delta} \left( \frac{x^2-1}{x^2-y^2} \right)^{\delta^2},
\end{align}
with
\begin{align}
    \mathcal{A} &= a_{+} a_{-} + b_{+} b_{-}, \quad \mathcal{B} = a_{+}^2 + b_{+}^2, \\[8pt]
    \mathcal{C} &= (x+1)^q \left[ x (1-y^2)(\lambda + \eta) a_{+} + y(x^2-1)(1-\lambda \eta) b_{+} \right],
\end{align}
where the functions $a_{\pm}$ and $b_{\pm}$ are given by
\begin{align}
    a_{\pm} &= (x \pm 1)^q \left[ x(1-\lambda \eta) \pm (1 + \lambda \eta) \right], \\[8pt]
    b_{\pm} &= (x \pm 1)^q \left[ y (\lambda + \eta) \mp (\lambda - \eta ) \right],
\end{align}
and the functions $\lambda$ and $\eta$ are defined by
\begin{align}
    \lambda &= \alpha \frac{(x+y)^{2q}}{(x^2-1)^q}, \quad \eta = \alpha \frac{(x-y)^{2q}}{(x^2-1)^q},
\end{align}
where $\alpha$, $\sigma$, and $q$ are the constants given by
\begin{align}
    \alpha = \frac{m - \sigma}{\bar{a}} = \frac{\bar{a}}{m + \sigma}, \quad \sigma = \sqrt{m^2 - \bar{a}^2}, \quad q = \delta -1,
\end{align}
and
\begin{align}
    x = \frac{r - m }{\sigma}, \quad y = \cos \theta,
\end{align}
are the prolate spheroidal coordinates.

The $\delta$-Kerr solution is characterized by three parameters: the mass parameter $m$, the rotation parameter $\bar{a}$, and the deformation parameter $\delta$, which measures the deviation from the Kerr geometry. Hereafter, we assume $m > 0$ and $0 \leq \bar{a} < m$ (so that $\sigma > 0$). Here, the overbar on the rotation parameter is used to distinguish it from the rotation parameter of the new solution. The external region of the spacetime corresponds to $x > 1$, i.e., $r > m + \sigma$. For $\delta = 1$ (i.e., $q = 0$), the solution reduces to the Kerr solution, whereas for $\bar{a} = 0$ it reduces to the ZV solution.

\subsection{Obtaining a new rotating Chazy--Curzon solution as a non-trivial \texorpdfstring{$\delta \to \infty$}{δ → ∞} limit of the \texorpdfstring{$\delta$}{δ}-Kerr solution} \label{subsec:ap_obtain_NRCC}
The ZV spacetime reduces to the CC spacetime in the limit $\delta \to \infty$ with its ADM mass held fixed. By analogy, one expects that a rotating CC spacetime can be obtained by taking the limit $\delta \to \infty$ of the $\delta$-Kerr spacetime, a rotating generalization of the ZV spacetime. Based on this idea, a previous work derived a rotating CC spacetime by considering such a limit of the $\delta$-Kerr spacetime~\cite{Turimov:2025txp}. However, although the metric obtained in Ref.~\cite{Turimov:2025txp} has a $g_{t\phi}$ component and thus appears to be rotating, as the authors also mentioned in that paper, it can be transformed into the static CC solution by a coordinate transformation $t-2\bar{a}\phi \to t$ with $\sigma \to M$. Therefore, the solution does not describe a genuinely rotating spacetime. 

We therefore revisit the deformation limit $\delta \to \infty$ of the $\delta$-Kerr spacetime and derive a genuinely rotating CC solution by taking the limit appropriately. For the resulting spacetime to have finite ADM mass and angular momentum, the other parameters must be scaled appropriately as $\delta \to \infty$. The ADM mass $M$ and angular momentum $J$ of the $\delta$-Kerr spacetime are given as follows~\cite{Toktarbay:2014yru}:
\begin{align}
    M = m + k, \quad J = \bar{a} ( m + 2 k),
\end{align}
where $k := q \sigma$. As we will see below, this parameter coincides with the parameter $k$ of the new rotating CC solution introduced in Sec.~\ref{sec:NRCCS}. 

In order to keep these conserved quantities finite during the limiting procedure, a natural choice is to fix $m$ and $k$. Let us therefore take the limit $\delta = 1 + k/\sigma \to \infty$ with $m$ and $k$ held
fixed. This requires $\sigma \to 0$ and $k > 0$. In this limit, we have
\begin{align}
    q = \frac{k}{\sigma} \to \infty, \quad \bar{a} = \sqrt{m^2 - \sigma^2} = m + \mathcal{O}(\sigma^2) \to m.
\end{align}
Accordingly, the angular momentum becomes $J \to m(m+2k) = M^2 - k^2$, where we have used $m = M - k$. Since $M = m + k > 0$, we can introduce the angular momentum per unit mass, $a := J/M$, and obtain $aM = M^2 - k^2$, or equivalently, $k^2 = M(M-a)$. Since $k > 0$, the parameters $m$ and $k$ are expressed in terms of $M$ and $a$ as
\begin{align}
    m = M - k, \quad k = \sqrt{M(M-a)}.
\end{align}
The conditions $k > 0$ and $m > 0$ then restrict the range of $a$ as
\begin{align}
    k^2 &= M(M-a) > 0 \implies a < M, \\[8pt]
    m &= M - k > 0 \implies M > k \implies M^2 > M(M-a) \implies a > 0. 
\end{align}
Thus, the limiting procedure yields the solution for $0 < a < M$. The resulting metric functions~\eqref{eq:f}--\eqref{eq:gamma} are, however, well defined also at the endpoints $a = 0$ ($k = M$, $m = 0$) and $a = M$ ($k = 0$, $m = M$), where they reduce to the static CC and extremal Kerr solutions, respectively (see Secs.~\ref{subsec:SCC} and~\ref{subsec:Ex_Kerr}). We therefore consider the whole range $0 \leq a \leq M$.

Taking the limit $\sigma \to 0$ with $m$ and $k$ held fixed, we also have
\begin{align}
    \alpha = \sqrt{ \frac{m-\sigma}{m+\sigma} } = 1 - \frac{\sigma}{m} + \mathcal{O}(\sigma^2). \label{eq:alpha_exp_sigma_1}
\end{align}
To evaluate the limits of the remaining functions, we introduce $R := r - m$.
Since the external region of the $\delta$-Kerr spacetime, $x > 1$, corresponds to
$R > \sigma$, it reduces to $R > 0$ in the limit $\sigma \to 0$. We therefore take the limit with $R$ ($> 0$) held fixed, so that $x = R/\sigma \to \infty$. We then find
\begin{align}
    \ln \left[ \frac{(x \pm y)^{2q}}{(x^2-1)^q} \right] = \pm S + \mathcal{O}(\sigma), \label{eq:Ln_eq_rel_1}
\end{align}
where $S$ is given in Eq.~\eqref{eq:NRCC_N_P_H_2}. From this, we obtain
\begin{align}
    \frac{(x \pm y)^{2q}}{(x^2-1)^q} = \mathrm{e}^{\pm S} + \mathcal{O}(\sigma). \label{eq:eq_rel_1_f0}
\end{align}
Setting $y = 1$ (i.e., $\cos \theta = 1$) in this expression, we also obtain
\begin{align}
    \frac{(x \pm 1)^{2q}}{(x^2-1)^q} = \mathrm{e}^{\pm 2k/R} + \mathcal{O}(\sigma). \label{eq:lim_x_2q_q}
\end{align}

From Eq.~\eqref{eq:eq_rel_1_f0} together with Eq.~\eqref{eq:alpha_exp_sigma_1}, it follows that
\begin{align}
    \lambda &= \mathrm{e}^{S} + \mathcal{O}(\sigma), \quad \eta = \mathrm{e}^{-S} + \mathcal{O}(\sigma), \\[8pt]
    \lambda + \eta &= 2 \cosh S + \mathcal{O}(\sigma), \quad \lambda - \eta = 2 \sinh S + \mathcal{O}(\sigma).
\end{align}
For the product $\lambda \eta$, we find
\begin{align}
    \ln \left( \lambda \eta \right) = \ln \left[ \alpha^2 \frac{(x^2-y^2)^{2q}}{(x^2-1)^{2q}} \right] = - \frac{2 \sigma}{m} P + \mathcal{O}(\sigma^2), \label{eq:rel_x2-1_0}
\end{align}
where $P$ is defined in Eq.~\eqref{eq:NRCC_N_P_H}. From this, we have
\begin{align}
    \lambda \eta = 1 - \frac{2\sigma}{m} P + \mathcal{O}(\sigma^2). \label{eq:rel_x2-1_0_2}
\end{align}
Similarly, we also obtain
\begin{align}
    \ln \left[ \left( \frac{x^2-1}{x^2-y^2} \right)^{\delta^2} \right] = - \frac{k^2}{R^2} \sin^2 \theta + \mathcal{O}(\sigma), \label{eq:lim_gamma_factor}
\end{align}
from which it follows that
\begin{align}
    \left( \frac{x^2-1}{x^2-y^2} \right)^{\delta^2} = \mathrm{e}^{- k^2 \sin^2 \theta /R^2} + \mathcal{O}(\sigma). \label{eq:lim_gamma_factor_exp}
\end{align}

From Eq.~\eqref{eq:rel_x2-1_0_2}, it follows that
\begin{align}
    1 - \lambda \eta &= \frac{2 \sigma}{m} P + \mathcal{O}(\sigma^2), \quad 1 + \lambda \eta = 2 + \mathcal{O}(\sigma), \notag \\[8pt]
    x(1-\lambda \eta) &= \frac{2R}{m} P + \mathcal{O}(\sigma), \quad \sigma (x^2-1)(1-\lambda \eta) = \frac{2R^2}{m} P + \mathcal{O}(\sigma).
\end{align}

Substituting these results into the definitions of $a_{\pm}$, $b_{\pm}$, $\mathcal{A}$, $\mathcal{B}$, and $\mathcal{C}$, we obtain
\begin{align}
    a_{\pm} &= (x \pm 1)^q \times \left[ \frac{2R}{m} \left( P \pm \frac{m}{R} \right) + \mathcal{O}(\sigma) \right], \\[8pt]
    b_{\pm} &= (x \pm 1)^q \times \left[ 2 \left( \cos \theta \cosh S \mp \sinh S \right) + \mathcal{O}(\sigma) \right], \\[8pt]
    \mathcal{A} &= (x^2-1)^q \times \frac{4R^2}{m^2} \left[  N + \mathcal{O}(\sigma) \right], \\[8pt]
    \mathcal{B} &= (x+1)^{2 q} \times \frac{4R^2}{m^2} \left[ \left( P + \frac{m}{R} \right)^2 + H^2 \frac{m^2}{R^2} + \mathcal{O}(\sigma)  \right], \\[8pt]
    \mathcal{C} &= (x+1)^{2q} \times \frac{4R^2}{m \sigma} \left[ \left(P+\frac{m}{R} \right) \sin^2 \theta \cosh S +  P H \cos \theta + \mathcal{O}(\sigma) \right],
\end{align}
where $N$ and $H$ are given in Eqs.~\eqref{eq:NRCC_N_P_H} and~\eqref{eq:NRCC_N_P_H_2}.

Using the limit~\eqref{eq:lim_x_2q_q}, we find that the metric functions $F$, $\omega$, and $\mathrm{e}^{2\gamma}$ reduce to 
\begin{align}
    F &= \frac{\mathcal{A}}{\mathcal{B}} \notag \\[8pt]
    &= \frac{(x^2-1)^q}{(x+1)^{2q}} \times \frac{ N + \mathcal{O}(\sigma) }{\left( P + m/R \right)^2 + H^2 (m / R)^2 + \mathcal{O}(\sigma) } \notag \\[8pt]
    &= \frac{N \mathrm{e}^{-2k/R} + \mathcal{O}(\sigma) }{\left( P + m/R \right)^2 + H^2 (m / R)^2} \to f, \\[8pt]
    \omega &= - 2 \left( \bar{a} - \sigma \frac{\mathcal{C}}{\mathcal{A}} \right) \notag \\[8pt] &=  -2m + \mathcal{O}(\sigma^2) + \left[ \frac{2m (x+1)^{2q}}{(x^2-1)^q} \times \frac{ \left(P+\frac{m}{R} \right) \sin^2 \theta \cosh S +  P H \cos \theta + \mathcal{O}(\sigma) }{ N + \mathcal{O}(\sigma) } \right] \notag \\[8pt]
    &= 2m \left\{ -1 + \frac{\mathrm{e}^{2k/R} + \mathcal{O}(\sigma) }{N + \mathcal{O}(\sigma) }  \left[ \left(P+\frac{m}{R} \right) \sin^2 \theta \cosh S +  P H \cos \theta + \mathcal{O}(\sigma) \right]  \right\} + \mathcal{O}(\sigma^2) \notag \\[8pt]
    &\to A, \\[8pt]
    \mathrm{e}^{2\gamma} &= \frac{1}{4} \left( 1 + \frac{m}{\sigma} \right)^2 \frac{\mathcal{A}}{(x^2 -1 )^\delta} \left( \frac{x^2-1}{x^2-y^2} \right)^{\delta^2} \notag \\[8pt]
    &= \frac{ R^2 (m+\sigma)^2 }{m^2 (R^2 - \sigma^2 )} \left[ N + \mathcal{O}(\sigma) \right] \left[ \mathrm{e}^{- k^2 \sin^2 \theta /R^2} + \mathcal{O}(\sigma) \right] \notag \\[8pt]
    &\to N \mathrm{e}^{- k^2 \sin^2 \theta /R^2},
\end{align}
where $f$ and $A$ are the metric functions of the new rotating CC solution given in Sec.~\ref{sec:NRCCS}, and we have used Eq.~\eqref{eq:lim_gamma_factor_exp} in the expression for $\mathrm{e}^{2\gamma}$. The last expression coincides with $\mathrm{e}^{2\gamma}$ of the new rotating CC solution.

Finally, noting that $r=R+m$ (i.e., $\dd{r} = \dd{R}$), and $\bar{a} = m + \mathcal{O}(\sigma^2)$, the remaining components of the metric behave as
\begin{align}
    \frac{\mathbb{B}}{\mathbb{A}} \dd{r}^2 &\to \dd{R}^2, \\[8pt]
    \mathbb{A} \, r^2 &\to R^2, \\[8pt]
    \mathbb{B} \, r^2 &\to R^2.
\end{align}
Substituting all of the above results into the $\delta$-Kerr solution, we finally obtain the metric of the new rotating CC solution presented in Eqs.~\eqref{eq:newmet_sc}--\eqref{eq:new_rot_CC_met_paras} in Sec.~\ref{sec:NRCCS}.

\subsection{Verification of the vacuum field equations}
We now verify directly that the solution obtained above satisfies the vacuum Einstein's equation. Introducing the Weyl canonical coordinates~\eqref{eq:WLP_ct}, the new solution takes the WLP form~\eqref{eq:met_WLP_form}. For a metric of this form, the vacuum Einstein's equation reduces to the following coupled equations for $f$ and $A$~\cite{Griffiths:2009dfa,Bini:2005dy}:
\begin{align}
    f \left( f_{,\rho \rho} + \frac{1}{\rho} f_{,\rho} + f_{,zz} \right) - f_{,\rho}^2 - f_{,z}^2 + \frac{1}{\rho^2} f^4 \left( A_{,\rho}^2 + A_{,z}^2 \right) = 0, \\[8pt]
    \left( \frac{1}{\rho} f^2 A_{,\rho} \right)_{,\rho} + \left( \frac{1}{\rho} f^2 A_{,z} \right)_{,z} = 0,
\end{align}
while the remaining metric function $\gamma$ is determined by
\begin{align}
    \gamma_{,\rho} &= \frac{\rho}{4 f^2} \left( f_{,\rho}^2 - f_{,z}^2 \right) - \frac{f^2}{4 \rho} \left( A_{,\rho}^2 - A_{,z}^2 \right), \\[8pt]
    \gamma_{,z} &= \frac{\rho}{2f^2} f_{,\rho} f_{,z} - \frac{f^2}{2 \rho} A_{,\rho} A_{,z}.
\end{align}
By direct computation, we have confirmed that the metric functions $f$, $A$, and $\gamma$ obtained above satisfy all of these equations. Therefore, the new solution is indeed a stationary, axisymmetric exact vacuum solution of Einstein's equation.

\bibliography{refs}
\bibliographystyle{JHEP}
\end{document}